\documentclass[11pt]{article}
\usepackage[margin=1in]{geometry}
\usepackage{amsmath,amssymb,amsthm}
\usepackage{booktabs,tabularx,multirow}
\usepackage{graphicx}
\usepackage[numbers,sort&compress]{natbib}
\usepackage{enumitem}
\usepackage{xcolor}
\usepackage[hidelinks]{hyperref}
\usepackage{caption}
\usepackage[section]{placeins}
\setlist{itemsep=2pt,topsep=4pt}

\newtheorem{proposition}{Proposition}
\theoremstyle{remark}
\newtheorem{remark}{Remark}

\newcommand{\R}{\mathbb{R}}
\newcommand{\Pdet}{P^{\mathrm{det}}}
\newcommand{\Punif}{P^{\mathrm{unif}}}
\newcommand{\Plr}{\widehat{P}^{\,\mathrm{lr}}}
\newcommand{\Pres}{\widehat{P}^{\,\mathrm{res}}}
\newcommand{\Ptr}{\widetilde{P}^{(r)}}

\title{Building AI Agents for Nonstationary Environments\texorpdfstring{\\}{} in Finance and Beyond}
\author{Irene Aldridge}
\date{}

\begin{document}
\maketitle

\begin{abstract}
\noindent
Many systems that learn to make a sequence of decisions by trial and error are built on the assumption that the world they act in does not change over time. Real data, such as stock market prices, routinely break this assumption. A common view is that a learner facing a changing world should update its beliefs as quickly as possible. We show that this view is incomplete: the right choice depends on whether the changes alter \emph{which} decision is best, or only \emph{how good} each decision is. We study this question in two settings. In a small simulated maze where the amount of randomness drifts over time but the best route never changes, cautious learners that average over long histories make the fewest costly mistakes, while fast-adapting learners make the most. In about eight and a half years of daily prices of a widely traded fund that follows five hundred large American companies, where the best decision does appear to change over time, the cautious learners lose money and only the learners that keep adapting earn a positive return. One of these adaptive learners is a new method we propose. It summarizes the recent behavior of the environment with a compact matrix factorization, keeps that summary consistent from one day to the next so that it does not jump around, and adds a measure of how much the recent behavior departs from the summary. In the fund application it gained about twenty-two percent and had the smallest peak-to-trough loss of all strategies tested, although simply buying and holding the fund earned more. The results suggest a simple question practitioners can ask before choosing a learning method: does the change in my data reverse which action is best?
\end{abstract}


\section{Introduction}

Reinforcement learning (RL) is the branch of machine learning concerned with agents that make a sequence of decisions, observe the consequences, and gradually learn which decisions lead to the best long-run outcomes. Classical RL algorithms assume that the environment is \emph{stationary}: the probabilities that govern what happens after each decision are the same today as they were yesterday. Under that assumption, the standard recipe is to let the learning rate (the weight given to each new observation) shrink over time. Early observations are then averaged together with later ones, random noise cancels out, and the agent's estimates converge to the correct values.

Many data science applications violate stationarity. Delivery times on a supply-chain route drift as carriers change their reliability; customer response to a recommendation shifts with seasons and trends; and in financial markets, the relationship between today's conditions and tomorrow's price movement changes from one period to the next. In these settings the environment changes continuously and usually without any announcement that it has changed. A widespread intuition is that the learner should therefore keep its learning rate high, or explicitly track change (for example with a Kalman filter or a short sliding window of recent data), so that it can follow the moving target.

This paper argues that the intuition is incomplete, and that the right choice depends on \emph{what kind} of change is happening. An everyday analogy helps. Suppose you learn the fastest route to work. If traffic becomes heavier on every road, all your travel times go up, but the fastest route is still the fastest route; recomputing the route every morning only exposes you to day-to-day noise. If a bridge on your route closes, however, the fastest route itself changes, and a driver who refuses to update keeps making the wrong choice. We call the first kind of change \emph{policy-invariant drift} (the values of actions change but their ranking does not) and the second \emph{policy-inverting drift} (the identity of the best action changes).

We study this distinction in two complementary settings. The first is a small, fully specified simulated environment (a $2\times 2$ grid ``maze'') in which we can compute the exact best decision at every moment and therefore measure exactly how much each learner loses. The second is a real application: an agent that decides each day how much money to invest in a fund that tracks the US stock market, using about eight and a half years of daily price data. Section~\ref{sec:spy-primer} explains the few financial concepts needed to follow this application; no prior knowledge of finance is assumed.

\paragraph{Contributions.} Our contributions are fourfold:
\begin{enumerate}[leftmargin=*]
\item \textbf{A practical distinction between two kinds of nonstationarity.} We separate drift that changes action values but preserves the ranking of actions (policy-invariant) from drift that reverses the ranking (policy-inverting), and show that the two call for opposite choices of learning method.
\item \textbf{An exactly solvable benchmark.} We formulate a $2\times 2$ grid environment whose randomness drifts over time, derive in closed form the region in which the best policy does not change (slip probability below $3/4$), and compute exact step-by-step regret (the shortfall relative to the best possible decision) for every learner.
\item \textbf{A stabilized low-rank feature construction.} We propose features built from a rolling-window singular value decomposition (SVD) of the estimated transition probabilities. We remove the arbitrary sign and rotation changes that make raw SVD outputs jump from one step to the next by aligning consecutive bases with an orthogonal Procrustes rotation, and we add the size of the approximation residual as an extra input that reflects recent change.
\item \textbf{Paired simulation and real-data evidence.} Using 30 paired simulation runs and an online evaluation on 2,179 trading days of daily US stock-index fund data (2018--2026), we show that long-memory learners are best under policy-invariant drift, whereas only adaptive learners, including the proposed method, earn positive returns in the market setting.
\end{enumerate}

\paragraph{Organization.} Section~\ref{sec:primer} gives a short primer on the RL concepts used in the paper. Section~\ref{sec:lit} reviews related work. Section~\ref{sec:grid} defines the simulated environment and derives its policy-invariance region. Section~\ref{sec:method} presents the low-rank feature construction. Section~\ref{sec:sim} reports simulation results, Section~\ref{sec:spy} the market application, Section~\ref{sec:limits} limitations, and Section~\ref{sec:concl} conclusions.

\section{A Short Primer on the Reinforcement Learning Concepts Used}\label{sec:primer}

Readers familiar with RL can skip this section. Table~\ref{tab:rl-glossary} summarizes the terms used throughout.

An RL problem is described by a \emph{Markov decision process} (MDP). At each step the agent observes a \emph{state} $s$ (a summary of the current situation), chooses an \emph{action} $a$, receives a numerical \emph{reward}, and moves to a new state $s'$ with probability $P(s'\mid s,a)$. The collection of these probabilities is called the \emph{transition kernel}. The agent's goal is to maximize the discounted sum of future rewards, where a \emph{discount factor} $\gamma\in(0,1)$ makes rewards received sooner count more.

The \emph{action value} $Q(s,a)$ is the expected discounted sum of future rewards if the agent takes action $a$ in state $s$ and acts well afterwards. If the agent knew the true $Q$, it would simply pick, in each state, the action with the largest value (the \emph{greedy} action). In practice $Q$ must be learned from experience. The most common family of methods, \emph{temporal-difference (TD) learning}, nudges the current estimate towards a target formed from the observed reward and the estimated value of the next state:
\begin{equation}\label{eq:td}
Q(s,a)\leftarrow Q(s,a)+\alpha\,\delta,\qquad \delta = r+\gamma\max_{a'}Q(s',a')-Q(s,a).
\end{equation}
Here $\delta$ is the \emph{TD error} (the ``surprise'' in the latest observation) and $\alpha$ is the \emph{step size} or learning rate. A small $\alpha$ averages over a long history and produces stable but slow-moving estimates; a large $\alpha$ reacts quickly but is noisy. When the environment is stationary, letting $\alpha$ shrink with the number of visits (a \emph{Robbins--Monro} schedule) guarantees convergence. To keep exploring, agents usually act greedily most of the time and choose a random action with a small probability $\epsilon$ (an \emph{$\epsilon$-greedy} policy).

A \emph{nonstationary} MDP is one in which the transition kernel $P_t$ changes with time $t$. In that case there is a different best value function $V_t^*$ at each moment, and a natural performance measure is \emph{dynamic regret}: the cumulative gap between the value the best possible policy could obtain at each step and the value the agent's current policy actually obtains. Lower regret is better.

\begin{table}[!htbp]
\centering
\caption{Glossary of reinforcement learning terms used in this paper.}\label{tab:rl-glossary}
\small
\begin{tabularx}{\textwidth}{@{}lX@{}}
\toprule
Term & Meaning \\
\midrule
State $s$, action $a$ & The situation the agent observes, and the decision it makes. \\
Transition kernel $P(s'\mid s,a)$ & Probability of moving to state $s'$ after taking action $a$ in state $s$. \\
Action value $Q(s,a)$ & Expected discounted future reward from taking $a$ in $s$. \\
Greedy action & The action with the largest estimated $Q(s,a)$ in the current state. \\
Step size $\alpha$ & Weight given to each new observation when updating estimates (learning rate). \\
TD error $\delta$ & Difference between the observed one-step target and the current estimate, eq.~\eqref{eq:td}. \\
Stationary / nonstationary & Whether the transition kernel stays fixed or changes over time. \\
Dynamic regret & Cumulative shortfall of the agent relative to the best decision at each moment. \\
Policy-invariant drift & The environment changes, but the ranking of actions (hence the best action) does not. \\
Policy-inverting drift & The environment changes so that a different action becomes best. \\
Plasticity loss & A learner's loss of ability to learn new information, e.g.\ because its step size has shrunk to near zero. \\
\bottomrule
\end{tabularx}
\end{table}

\section{Related Literature}\label{sec:lit}

Our work connects two bodies of research: reinforcement learning when the environment changes over time, and the use of RL for sequential decisions in financial markets.

\subsection{Reinforcement learning in changing environments}

\paragraph{Forgetting, restarts, and dynamic regret.} The classical stationarity assumption in RL with a finite number of states (tabular RL) was relaxed by \citet{jaksch2010}, who analyzed the UCRL2 algorithm when the environment changes abruptly a limited number of times, handling each change by periodically restarting the learner. \citet{gajane2018} and \citet{cheung2020} proposed algorithms that use only a sliding window of recent data, or tune the amount of forgetting online, and proved regret bounds that grow with the total amount of change in the environment over time (the \emph{variation budget}). \citet{wei2021} gave a general reduction that achieves the best known dynamic regret without knowing in advance how fast the environment changes, and subsequent work extended these ideas to settings where the value function is approximated by linear or more general functions \citep{touati2020,zhou2022,feng2023}.

\paragraph{Kalman filtering of value functions.} Another line treats the unknown values as a hidden quantity that evolves over time and estimates it with a Kalman filter, the standard tool for tracking a moving quantity from noisy measurements. This view was introduced by \citet{choi2006} and developed into Kalman Temporal Differences by \citet{geist2010}; \citet{shashua2020} extended it to neural-network value functions and simplified covariance structures to track nonstationary values.

\paragraph{Learning the step size itself.} Rather than fixing the step size by hand, \citet{sutton1992} proposed Incremental Delta-Bar-Delta (IDBD), which adjusts a separate step size for each parameter by gradient descent on the prediction error. \citet{kearney2019} extended IDBD to TD learning (TIDBD), and \citet{xu2018} generalized such ``meta-gradient'' adaptation to other hyperparameters. \citet{dohare2024} documented \emph{loss of plasticity}: learners whose step sizes decay, or whose parameters saturate, gradually lose the ability to learn when the data distribution keeps shifting.

\paragraph{Hidden regimes.} When the changes follow a small number of recurring patterns (\emph{regimes}), one can model the regime as a hidden variable. Hidden-mode MDPs \citep{choi2000} and change-point detection methods \citep{padakandla2020} infer the current regime online from recent transitions.

\subsection{Reinforcement learning for financial decisions}

\paragraph{Learning to trade directly.} \citet{moody2001} showed that an RL agent can learn trading decisions directly, rather than first forecasting prices and then applying hand-made rules, and that including trading costs in the reward prevents the agent from trading too often. Surveys by \citet{fischer2018} and \citet{hambly2023} review RL for portfolio allocation, trade execution, and related problems, and identify changing return distributions and trading costs as the main reasons standard Q-learning agents fail in practice.

\paragraph{Trading costs and execution.} Classical work on executing large trades balances the price impact of trading quickly against the risk of prices moving while trading slowly \citep{almgren2001}. \citet{nevmyvaka2006} gave an early large-scale demonstration of tabular RL for this execution problem, and \citet{buehler2019} used deep learning to hedge risk in the presence of trading costs. Our application includes a cost proportional to the amount traded, which lets us show how often-changing decisions are penalized.

\paragraph{Market regimes and volatility measurement.} \citet{hamilton1989} introduced Markov-switching models, in which an economic time series moves between hidden regimes with different statistical behavior; regime-dependent behavior has since been central to the study of asset allocation. To measure how much prices fluctuate within each day, we use the estimator of \citet{parkinson1980}, which uses the day's highest and lowest prices and is considerably more precise than estimators based only on daily closing prices.

\section{A Controlled Test Bed: A Drifting $2\times 2$ Grid}\label{sec:grid}

We first study a small environment in which every quantity can be computed exactly. It is an episodic nonstationary MDP indexed by step $t\in\{0,1,2,\dots\}$,
\begin{equation}
\mathcal{M}_t=(\mathcal{S},\mathcal{A},P_t,R,\gamma,H),
\end{equation}
in which the transition kernel $P_t$ changes over time and is never shown to the agent.

\subsection{States, actions, and the grid}

\begin{itemize}[leftmargin=*]
\item \textbf{States.} Four cells of a $2\times 2$ grid, $\mathcal{S}=\{0,1,2,3\}$, with (row, column) coordinates $(0,0)$, $(0,1)$, $(1,0)$, and $(1,1)$. Each episode starts at $(0,0)$ and ends when the agent reaches the goal cell $(1,1)$.
\item \textbf{Actions.} Four moves, $\mathcal{A}=\{\text{Up},\text{Down},\text{Left},\text{Right}\}$. Let $f(s,a)$ be the cell reached by moving from $s$ in direction $a$ with no randomness; a move into the edge of the grid leaves the agent where it is:
\begin{equation}
\begin{aligned}
f\big((r,c),\text{Up}\big)&=(\max(0,r-1),c), & f\big((r,c),\text{Down}\big)&=(\min(1,r+1),c),\\
f\big((r,c),\text{Left}\big)&=(r,\max(0,c-1)), & f\big((r,c),\text{Right}\big)&=(r,\min(1,c+1)).
\end{aligned}
\end{equation}
\end{itemize}

\subsection{Drifting randomness and rewards}

At each step, the agent's intended move may ``slip.'' The slip probability $\eta_t\in[0,\eta_{\max}]$, with $\eta_{\max}=0.8$, starts at $\eta_0=0.10$ and follows a random walk that is kept inside $[0,\eta_{\max}]$:
\begin{equation}\label{eq:drift}
\eta_{t+1}=\operatorname{clip}\big(\eta_t+\varepsilon_t,\;0,\;\eta_{\max}\big),\qquad \varepsilon_t \overset{\text{i.i.d.}}{\sim}\mathcal{N}(0,\sigma_{\mathrm{drift}}^2).
\end{equation}
We consider calm ($\sigma_{\mathrm{drift}}=0.01$), moderate ($0.03$), and high ($0.06$) drift. When the agent intends action $a$, the action actually executed, $\tilde a$, is
\begin{equation}\label{eq:slip}
\Pr(\tilde a=a'\mid a,\eta_t)=
\begin{cases}
1-\eta_t, & a'=a,\\[2pt]
\eta_t/3, & a'\neq a,
\end{cases}
\end{equation}
that is, with probability $\eta_t$ the agent executes one of the other three moves, chosen uniformly. The resulting transition kernel is $P_t(s'\mid s,a)=\sum_{a'}\Pr(\tilde a=a'\mid a,\eta_t)\,\mathbb{1}[f(s,a')=s']$.

Rewards do not change over time: entering the goal earns $+10$, and every other step costs $-1$. Episodes end at the goal or are cut off after $H=50$ steps, and the discount factor is $\gamma=0.95$.

\subsection{When does the best policy stay the same?}\label{sec:invariance}

The kernel has a simple structure that makes the effect of drift transparent. Define two fixed $16\times 4$ matrices, with one row for each (state, action) pair and one column for each next state:
\begin{equation}
\Pdet\big[(s,a),s'\big]=\mathbb{1}[f(s,a)=s'],\qquad
\Punif\big[(s,a),s'\big]=\tfrac14\,\#\{a'\in\mathcal{A}: f(s,a')=s'\}.
\end{equation}
$\Pdet$ describes moves without randomness; $\Punif$ describes choosing a move uniformly at random, and so does not depend on the intended action $a$. Writing \eqref{eq:slip} as $\Pr(\tilde a=a')=(1-\tfrac43\eta_t)\,\mathbb{1}[a'=a]+\tfrac{\eta_t}{3}$ gives
\begin{equation}\label{eq:kernel}
P_t=\Big(1-\tfrac43\eta_t\Big)\Pdet+\tfrac43\eta_t\,\Punif .
\end{equation}
Thus all drift in the environment is driven by a single number, $\eta_t$, which moves the kernel along the line segment between two fixed matrices.

Because the reward depends only on the cell entered, write $G_t(s')=R(s')+\gamma V_t^*(s')$ for the value of entering cell $s'$, where $V^*_t$ is the optimal value function under the frozen kernel $P_t$. Then
\begin{equation}\label{eq:qdecomp}
Q_t^*(s,a)=\Big(1-\tfrac43\eta_t\Big)\,G_t\big(f(s,a)\big)+\underbrace{\tfrac{\eta_t}{3}\textstyle\sum_{a'\in\mathcal{A}}G_t\big(f(s,a')\big)}_{\text{does not depend on }a}.
\end{equation}
The second term is the same for every action, so the ranking of actions is determined entirely by the first term. When $\eta_t<3/4$ its coefficient is positive and the best action is the one whose intended destination has the highest value, i.e.\ moving towards the goal. When $\eta_t>3/4$ the coefficient is negative and the ranking flips: the best action is to aim \emph{away} from the goal (for example into a wall), so that the more likely slips carry the agent towards it.

Consequently, although the values $Q^*_t(s,a)$ change substantially as $\eta_t$ moves, the best action stays the same throughout $\eta_t\in[0,0.75)$, which is $93.75\%$ of the allowed range $[0,0.8]$. It flips only in the narrow band $\eta_t\in(0.75,0.80]$. In the terminology of the introduction, this environment exhibits policy-invariant drift almost all of the time.

\subsection{Performance measure}

Let $V_t^{\pi_t}(s)$ be the exact value of the agent's current $\epsilon$-greedy policy $\pi_t$ (with $\epsilon=0.10$) under $P_t$. Over $T$ steps we measure cumulative dynamic regret,
\begin{equation}\label{eq:regret}
R_T=\sum_{t=1}^{T}\Big(V_t^*(s_t)-V_t^{\pi_t}(s_t)\Big),
\end{equation}
which is computable exactly in this small environment because $P_t$ is known to the experimenter.

\section{Method: Stabilized Low-Rank Features of the Transition Matrix}\label{sec:method}

The idea of the proposed method is to give the learner a compact, low-noise summary of how the environment has recently been behaving, together with a signal of how much that behavior departs from the summary.

\subsection{Rolling estimate and low-rank approximation}

At each step we estimate the transition kernel from the most recent $W_{\mathrm{svd}}=120$ transitions, counting how often each (state, action) pair led to each next state and adding a small constant $\kappa=0.1$ to every count before normalizing (Laplace smoothing, which avoids zero probabilities when data are scarce). This yields a $16\times 4$ matrix $\widehat P_t$ with one row per (state, action) pair.

The singular value decomposition (SVD) writes any matrix as a sum of rank-one pieces ordered by importance, $\widehat P_t=\sum_k \sigma_{t,k}\,u_{t,k}v_{t,k}^{\top}=U_t\Sigma_tV_t^{\top}$, where the singular values $\sigma_{t,1}\ge\sigma_{t,2}\ge\cdots\ge 0$ measure the importance of each piece. Keeping only the first $r$ pieces gives the rank-$r$ truncation
\begin{equation}\label{eq:trunc}
\Ptr_t \;:=\; \sum_{k=1}^{r}\sigma_{t,k}\,u_{t,k}v_{t,k}^{\top}\;=\;U_{t,1:r}\,\Sigma_{t,1:r}\,V_{t,1:r}^{\top},
\end{equation}
where $U_{t,1:r}\in\R^{16\times r}$ and $V_{t,1:r}\in\R^{|\mathcal{S}|\times r}$ contain the first $r$ left and right singular vectors and $\Sigma_{t,1:r}=\operatorname{diag}(\sigma_{t,1},\dots,\sigma_{t,r})$. By the Eckart--Young theorem \citep{eckart1936}, $\Ptr_t$ is the closest rank-$r$ matrix to $\widehat P_t$ in Frobenius norm. We use $r=2$. Because $\Ptr_t$ need not have nonnegative rows summing to one, we project each row onto the probability simplex, denoted $\Pi_\Delta$, and define
\begin{equation}\label{eq:lr-res}
\Plr_t=\Pi_\Delta\big(\Ptr_t\big)\quad\text{(low-rank component)},\qquad \Pres_t=\widehat P_t-\Plr_t\quad\text{(residual)}.
\end{equation}

\begin{remark}[Low rank is not the same as stationary]\label{rem:lowrank}
The truncation in \eqref{eq:trunc} is a \emph{denoising} step; it does not extract a time-invariant part of the environment, and $\Plr_t$ changes over time. Low rank and stationarity are logically independent properties. A sequence of rank-one matrices $u_tv_t^{\top}$ can change arbitrarily from one step to the next, and a matrix that never changes can have full rank. What the truncation does is discard the directions with the smallest singular values, where the sampling noise of a 120-transition window is largest relative to the signal; this lowers the variance of the features built from it.

A truncated SVD would track a fixed matrix only under additional assumptions. For example, if $P_t=L+E_t$ with $L$ fixed and of rank $r$, and the time-varying part $E_t$ is small in spectral norm relative to $\sigma_r(L)$, then Wedin's perturbation theorem \citep{wedin1972} keeps the top-$r$ singular subspaces of $P_t$ close to those of $L$. Our grid does not satisfy this condition in general: by \eqref{eq:kernel}, the time-varying part is $\tfrac43\eta_t(\Punif-\Pdet)$, which is not small when $\eta_t$ is large. For this reason we speak of a low-rank component and a residual, not of a ``stationary'' component and a ``drift'' component. The residual also contains genuine signal, since $\widehat P_t$ generally has rank greater than two; we use its size only as an additional input that changes when the environment changes, without claiming that it isolates the change.
\end{remark}

\subsection{Removing arbitrary jumps in the SVD: Procrustes alignment}

An SVD is not unique. Each pair of singular vectors $(u_{t,k},v_{t,k})$ can be replaced by $(-u_{t,k},-v_{t,k})$ without changing the matrix, and when two singular values are close the corresponding vectors can rotate within their common plane. A numerical SVD routine therefore may return vectors whose signs or orientation change from one step to the next even when $\widehat P_t$ barely changes. Features built directly from such vectors would jump around for no reason. We remove this arbitrariness by rotating the current basis to be as close as possible to the basis used at the previous step.

\begin{proposition}[Orthogonal Procrustes alignment]\label{prop:procrustes}
Let $A=V_{t,1:r}\in\R^{|\mathcal{S}|\times r}$ be the current right singular vectors and let $B_{t-1}\in\R^{|\mathcal{S}|\times r}$ be the reference basis from the previous step. Compute the SVD $A^{\top}B_{t-1}=P\,S\,Q^{\top}$ (the factors $P$ and $Q$ here are $r\times r$ orthogonal matrices and are unrelated to the transition kernel).
\begin{enumerate}[label=(\roman*),leftmargin=*]
\item The orthogonal matrix $R_t$ minimizing $\|AR-B_{t-1}\|_F$ over all $R$ with $R^{\top}R=I_r$ is $R_t=PQ^{\top}$.
\item Define the aligned factors $\widetilde U_t=U_{t,1:r}R_t$, $\widetilde V_t=V_{t,1:r}R_t$, and $\widetilde\Sigma_t=R_t^{\top}\Sigma_{t,1:r}R_t$. Then $\widetilde U_t$ and $\widetilde V_t$ have orthonormal columns and $\widetilde U_t\widetilde\Sigma_t\widetilde V_t^{\top}=\Ptr_t$, the rank-$r$ truncation in \eqref{eq:trunc}. Alignment therefore changes only how the truncation is represented, not the truncation itself.
\item If $R_t$ only flips signs (a diagonal matrix with entries $\pm 1$), then $\widetilde\Sigma_t=\Sigma_{t,1:r}$. In general $\widetilde\Sigma_t$ is symmetric but not diagonal.
\end{enumerate}
\end{proposition}

\begin{proof}
(i) For orthogonal $R$, $\|AR-B_{t-1}\|_F^2=\|A\|_F^2+\|B_{t-1}\|_F^2-2\operatorname{tr}(R^{\top}A^{\top}B_{t-1})$, so the problem is to maximize $\operatorname{tr}(R^{\top}PSQ^{\top})=\operatorname{tr}(Q^{\top}R^{\top}P\,S)$. Since $Q^{\top}R^{\top}P$ is orthogonal and $S$ is diagonal with nonnegative entries, the trace is maximized when $Q^{\top}R^{\top}P=I_r$, i.e.\ $R=PQ^{\top}$ \citep{schonemann1966}. (ii) Orthonormality is preserved by multiplication with an orthogonal matrix, and $\widetilde U_t\widetilde\Sigma_t\widetilde V_t^{\top}=U_{t,1:r}R_tR_t^{\top}\Sigma_{t,1:r}R_tR_t^{\top}V_{t,1:r}^{\top}=U_{t,1:r}\Sigma_{t,1:r}V_{t,1:r}^{\top}$. (iii) A diagonal sign matrix commutes with the diagonal matrix $\Sigma_{t,1:r}$.
\end{proof}

When the leading singular values are well separated, as is typical here, consecutive bases differ mainly by sign flips, $R_t$ is close to a diagonal sign matrix, and $\widetilde\Sigma_t$ is close to $\Sigma_{t,1:r}$.

\subsection{Learners built on these features}

Both spectral learners represent action values as a linear function of a feature vector, $Q_t(s,a)=w_a^{\top}\phi_t(s)$, and update the weights $w_a$ with normalized semi-gradient TD learning (the function-approximation counterpart of \eqref{eq:td}).

\begin{itemize}[leftmargin=*]
\item \textbf{Unaligned SVD ($r=2$).} Features $\phi_t^{\mathrm{raw}}(s)\in\R^{20}$: a one-hot indicator of the current state ($\R^4$) and the low-rank estimated transition probabilities from that state for all four actions, $\operatorname{vec}(\Plr_t[s,\cdot,\cdot])\in\R^{16}$. Initial step size $\alpha_0=0.15$.
\item \textbf{Procrustes-SVD + Drift (proposed).} Features $\phi_t^{\mathrm{proc}}(s)\in\R^{30}$: the 20 features above, plus the aligned spectral coordinates of the four (state, action) rows of state $s$, $\operatorname{vec}(\widetilde U_t[s,\cdot,\cdot]\,\Sigma_{t,1:r})\in\R^{8}$, plus two residual sizes, a global one $\rho_{\mathrm{glob}}(t)=\tfrac14\|\Pres_t\|_F$ and a local one $\rho_{\mathrm{loc}}(t,s)=\tfrac12\|\Pres_t[s,\cdot,\cdot]\|_F$. Initial step size $\alpha_0=0.18$.
\end{itemize}

\section{Simulation Results}\label{sec:sim}

\subsection{The seven learners compared}

Table~\ref{tab:methods} describes the seven learners in plain terms. They span the main strategies for coping with change: averaging over all history, weighting recent data at a fixed rate, using only a recent window, tracking change explicitly with a Kalman filter, learning the step size, and the two spectral feature methods of Section~\ref{sec:method}.

\begin{table}[!htbp]
\centering
\caption{The seven learners compared, and how each copes with change.}\label{tab:methods}
\small
\begin{tabularx}{\textwidth}{@{}lX@{}}
\toprule
Learner & Idea \\
\midrule
Decaying-Alpha ($n^{-0.85}$) & Q-learning whose step size shrinks with the number of visits $n$ (Robbins--Monro). Averages over the whole history: very stable, but slow to react. \\
Constant-Alpha ($\alpha=0.15$) & Q-learning with a fixed step size, so older observations are forgotten at a constant rate. \\
Sliding-Window ($W=30$) & Estimates action values from only the $W=30$ most recent observations. Reacts fast to change but uses little data. \\
KTD-Q (Kalman filter) & Treats the action values as a hidden quantity that keeps moving, and tracks it with a Kalman filter that also tracks the uncertainty of every estimate and how estimates co-vary \citep{geist2010}. \\
TD-IDBD (meta-gradient) & Learns a separate step size for each state--action pair, increasing it when errors keep pointing in the same direction \citep{kearney2019}. \\
Unaligned SVD ($r=2$) & Linear learner using the rank-2 transition features of Section~\ref{sec:method}, without alignment or residual features. \\
Procrustes-SVD + Drift & The proposed learner: aligned rank-2 features plus residual-size features (Section~\ref{sec:method}). \\
\bottomrule
\end{tabularx}
\end{table}

\subsection{An illustrative single run}

Before turning to averages over many runs, Table~\ref{tab:traj} shows checkpoints from one representative run with moderate drift ($\sigma_{\mathrm{drift}}=0.03$). The shortest path from start to goal takes two steps and earns $-1+10=+9$. When $\eta_t$ drifted up to $0.29$ around episode 50, slips caused three extra steps and the episode earned $+6$. As $\eta_t$ drifted back down to between $0.011$ and $0.131$ (episodes 100--250), the learned policy consistently took the two-step path.

\begin{table}[ht]
\centering
\caption{Checkpoints from a single representative run with moderate drift ($\sigma_{\mathrm{drift}}=0.03$).}\label{tab:traj}
\small
\begin{tabular}{@{}cccl@{}}
\toprule
Episode & Slip probability $\eta_t$ & Episode reward & Observed behavior \\
\midrule
50  & 0.290 & 6.0 & Moderate slip excursion; three extra steps \\
100 & 0.131 & 9.0 & Calm period; optimal two-step path \\
150 & 0.015 & 9.0 & Nearly deterministic; optimal two-step path \\
200 & 0.011 & 9.0 & Nearly deterministic; optimal two-step path \\
250 & 0.094 & 9.0 & Low slip; optimal two-step path \\
\bottomrule
\end{tabular}
\end{table}

\subsection{Design of the simulation study}

We ran $N=30$ independent repetitions (random seeds $100,\dots,129$), each with $E=400$ episodes, $\gamma=0.95$, $\epsilon=0.10$, and each of the three drift levels. The comparison is \emph{paired}: within a given seed and drift level, all seven learners face exactly the same sequence of slip probabilities $\{\eta_t\}$, so differences in regret reflect the learners rather than luck in the environment. We compare each learner with the learner that has the lowest mean regret using a two-sided paired Wilcoxon signed-rank test, and adjust the six resulting $p$-values for multiple comparisons with the Holm--Bonferroni procedure.

\begin{table}[!htbp]
\centering
\caption{Cumulative dynamic regret $R_T$ (eq.~\ref{eq:regret}) over 400 episodes, mean $\pm$ 95\% confidence interval across 30 paired runs; lower is better. The last column gives Holm-adjusted $p$-values from paired Wilcoxon signed-rank tests against the best learner at $\sigma_{\mathrm{drift}}=0.06$ (Decaying-Alpha).}\label{tab:mc}
\small
\begin{tabular}{@{}lcccc@{}}
\toprule
Learner & $\sigma_{\mathrm{drift}}=0.01$ & $\sigma_{\mathrm{drift}}=0.03$ & $\sigma_{\mathrm{drift}}=0.06$ & $p_{\mathrm{Holm}}$ ($\sigma=0.06$) \\
\midrule
KTD-Q (Kalman filter)      & 1,407.0 $\pm$ 283.3 & 2,541.8 $\pm$ 575.4 & 2,358.0 $\pm$ 356.2 & $<0.001^{***}$ \\
TD-IDBD (meta-gradient)    & 684.9 $\pm$ 176.5 & 1,270.3 $\pm$ 347.3 & 1,392.6 $\pm$ 235.0 & $<0.001^{***}$ \\
Procrustes-SVD + Drift     & 576.2 $\pm$ 134.3 & 989.7 $\pm$ 182.1 & 1,004.0 $\pm$ 180.4 & $0.015^{*}$ \\
Sliding-Window ($W=30$)    & 607.5 $\pm$ 145.6 & 1,125.9 $\pm$ 212.5 & 1,110.7 $\pm$ 156.9 & $<0.001^{***}$ \\
Unaligned SVD ($r=2$)      & 547.2 $\pm$ 134.8 & 915.1 $\pm$ 172.7 & 881.0 $\pm$ 135.8 & $0.191$ \\
Constant-Alpha ($\alpha=0.15$) & 584.4 $\pm$ 131.0 & 1,004.3 $\pm$ 227.8 & 1,062.0 $\pm$ 235.2 & $0.002^{**}$ \\
Decaying-Alpha ($n^{-0.85}$) & 587.0 $\pm$ 129.4 & 815.3 $\pm$ 152.5 & 836.7 $\pm$ 117.2 & reference \\
\bottomrule
\end{tabular}

\smallskip
\footnotesize ${}^{*}p<0.05$, ${}^{**}p<0.01$, ${}^{***}p<0.001$ (two-sided paired Wilcoxon signed-rank test, Holm-adjusted, $N=30$).
\end{table}

\subsection{Findings: when the best action does not change, stability wins}

Table~\ref{tab:mc} shows four patterns.

\begin{enumerate}[leftmargin=*]
\item \textbf{Long-memory and low-noise learners do best.} With calm drift ($\sigma_{\mathrm{drift}}=0.01$), Unaligned SVD has the lowest mean regret ($547.2\pm134.8$) and is statistically indistinguishable from Decaying-Alpha ($p_{\mathrm{Holm}}=1.000$), Constant-Alpha ($p_{\mathrm{Holm}}=1.000$), and Sliding-Window ($p_{\mathrm{Holm}}=0.421$). With moderate and high drift, Decaying-Alpha has the lowest mean regret ($815.3\pm152.5$ and $836.7\pm117.2$), with Unaligned SVD a close second ($915.1\pm172.7$ and $881.0\pm135.8$; $p_{\mathrm{Holm}}=0.191$ at $\sigma_{\mathrm{drift}}=0.06$).

The explanation follows from Section~\ref{sec:invariance}. While $\eta_t<3/4$, the best action never changes, so the only way to incur regret is for random noise in the estimates to temporarily reorder two actions and lead the agent to the wrong one. Decaying-Alpha averages over the entire history, which shrinks this noise. The rank-2 SVD features help for a related reason: as discussed in Remark~\ref{rem:lowrank}, the truncation discards the directions in which the window estimate is dominated by sampling noise, so the features are less noisy. Neither mechanism makes the environment, or the features, stationary; the features continue to change as $\eta_t$ changes. What both provide is lower variance, and under policy-invariant drift lower variance is what matters.

\item \textbf{Aggressive trackers incur the most regret.} KTD-Q has the highest regret at every drift level ($1{,}407.0$, $2{,}541.8$, and $2{,}358.0$; $p_{\mathrm{Holm}}<0.001$ at $\sigma_{\mathrm{drift}}=0.06$). The Kalman filter keeps a full $16\times16$ covariance across all state--action values, with observation vector $H_t=e_{s_t,a_t}^{\top}-\gamma e_{s_{t+1},a^*}^{\top}$, and assumes the values keep moving (process noise $0.05$). It therefore never stops reacting, and each update also shifts the estimates of competing actions at the start cell. These fluctuations repeatedly change the greedy action. TD-IDBD ($1{,}392.6\pm235.0$ at $\sigma_{\mathrm{drift}}=0.06$, $p_{\mathrm{Holm}}<0.001$) shows a related problem: the large jump between the step penalty ($-1$) and the goal reward ($+10$) looks to it like a systematic change, so it increases its step sizes and its action rankings become unstable.

\item \textbf{The proposed learner sits between the two groups.} At moderate and high drift, the proposed learner ($989.7\pm182.1$ and $1{,}004.0\pm180.4$) has lower mean regret than Sliding-Window, Constant-Alpha, TD-IDBD, and KTD-Q, although its confidence intervals overlap with those of Sliding-Window and Constant-Alpha. It has significantly higher regret than Decaying-Alpha at $\sigma_{\mathrm{drift}}=0.06$ ($p_{\mathrm{Holm}}=0.015$). This is expected: its extra features are designed to react to change, which is not useful when the best action never changes.

\item \textbf{Regret levels off at high drift.} Moving from $\sigma_{\mathrm{drift}}=0.03$ to $0.06$ does not double regret; it stays roughly flat. The upper bound $\eta_{\max}=0.8$ limits how far the slip probability can wander, and in particular limits time spent in the narrow band $(0.75,0.80]$ where the best action flips.
\end{enumerate}

\section{Application: Daily Investment Decisions in a US Stock-Index Fund}\label{sec:spy}

The grid environment changes values but almost never changes the best action. Financial markets are a natural test of the opposite case, because the decision that pays off (for instance, being invested versus staying in cash) appears to change from one period to another. This section adapts the framework to real market data.

\subsection{What the reader needs to know about the financial setting}\label{sec:spy-primer}

The data are daily prices of the \emph{SPDR S\&P 500 ETF Trust} (ticker symbol SPY). An \emph{exchange-traded fund} (ETF) is a basket of assets that trades like a single share; SPY holds the stocks of the roughly 500 large US companies in the S\&P 500 index, so its price is a commonly used summary of the US stock market. Table~\ref{tab:fin-glossary} defines the financial terms used below. Two ideas matter most. First, the agent's decision is how much of its money to have invested in the fund the next day; it gains when the price rises and loses when it falls, in proportion to the amount invested. Second, every change in that amount incurs a small trading cost, so an agent that changes its mind often pays for it.

\begin{table}[!htbp]
\centering
\caption{Glossary of financial terms used in Section~\ref{sec:spy}.}\label{tab:fin-glossary}
\small
\begin{tabularx}{\textwidth}{@{}lX@{}}
\toprule
Term & Meaning \\
\midrule
Daily bar (OHLC) & The four prices recorded for a trading day: Open (first), High, Low, and Close (last). \\
Return & Percentage change in price over a period, e.g.\ from one day's close to the next. \\
Position / exposure & Fraction of the agent's capital invested in the fund: 0 (all cash), 0.5, or 1 (fully invested). \\
Short position & A negative exposure ($-0.5$ here): the agent gains when the price falls and loses when it rises. \\
Trading cost; basis point (bp) & Cost of changing a position, charged in proportion to the amount traded. One basis point is 0.01\%, so a 2\,bp cost on a trade of \$1 is \$0.0002. \\
Volatility & How much the price fluctuates. ``High-volatility'' periods have large daily price swings. \\
Moving average & Average of recent prices; the exponential version weights recent days more. A price above its moving average indicates an upward trend. \\
Bull / bear market & Periods of generally rising (bull) or falling (bear) prices. \\
Regime & A period during which the market behaves in a consistent way, e.g.\ calm and rising. \\
Buy-and-hold & The simplest benchmark: invest everything at the start and never trade. \\
Cumulative return & Total percentage gain or loss over the whole period. \\
Sharpe ratio & Average daily return divided by its standard deviation, scaled to a yearly figure; a signal-to-noise ratio of returns. Higher is better; it rewards gains and penalizes erratic ones. \\
Maximum drawdown & The largest percentage fall from a previous peak in wealth to a later low point; a measure of worst-case loss for someone who invested at the worst time. \\
\bottomrule
\end{tabularx}
\end{table}

\subsection{Turning market data into a four-state decision problem}

The sample consists of 2,179 trading days, from March 29, 2018 to November 27, 2026. At the close of each day $t$, the agent observes a state built only from information available at that time:

\begin{enumerate}[leftmargin=*]
\item \textbf{Trend.} $b_t^{\mathrm{trend}}=1$ if the closing price $C_t$ is above its 20-day exponential moving average (an upward or ``bull'' trend), and $0$ otherwise (a downward or ``bear'' trend).
\item \textbf{Volatility.} $b_t^{\mathrm{vol}}=1$ if the day's price range is unusually wide, and $0$ otherwise. We measure the range with the estimator of \citet{parkinson1980}, $\hat\sigma_{P,t}=\sqrt{\ln(H_t/L_t)^2/(4\ln 2)}$, where $H_t$ and $L_t$ are the day's highest and lowest prices, and call the day high-volatility if $\hat\sigma_{P,t}$ exceeds its median over the previous 60 days.
\end{enumerate}

The state $s_t=2\,b_t^{\mathrm{trend}}+b_t^{\mathrm{vol}}\in\{0,1,2,3\}$ thus has the same four-cell structure as the grid. Over the sample, the market spent 5.83\% of days in State~0 (bear, low volatility), 25.20\% in State~1 (bear, high volatility), 46.21\% in State~2 (bull, low volatility), and 22.76\% in State~3 (bull, high volatility). The market moved between states frequently: measured over trailing 20-day windows, the average rate of state changes was $\bar\eta=0.397$ (standard deviation $0.166$).

Each day the agent chooses one of four positions for the next day: Flat ($w=0$), Half-Long ($w=0.5$), Full-Long ($w=1$), or Short ($w=-0.5$). Its reward is the resulting return net of trading costs,
\begin{equation}
r_{t+1}=w_{a_t}\,R_{t+1}-c\,\big|w_{a_t}-w_{a_{t-1}}\big|,
\end{equation}
where $R_{t+1}$ is the fund's return from day $t$ to day $t+1$ and $c=2$\,bp $=0.0002$. The discount factor is $\gamma=0.95$.

\paragraph{How this relates to the grid.} Two differences are worth stating plainly. First, the agent's position does not influence which market state comes next; actions affect only the reward. Second, $\bar\eta=0.397$ is the rate at which the market changes state, not a slip probability in the sense of Section~\ref{sec:grid}, so it should not be compared with the grid's threshold of $3/4$. We call the market setting policy-inverting for a different reason: the position that pays off in a given state is not fixed over time. For example, being invested during a bull trend with high volatility is profitable in some years and loss-making in others. We treat this as a working hypothesis; it is consistent with the results below, but the results do not prove it.

\paragraph{Evaluation protocol.} All learners learn online: on each day, the decision uses only data up to that day's close, and the learner is updated only after the next day's return is observed. There is no separate training period, so every reported figure reflects performance on data that the learner had not seen when it made each decision.

\subsection{Results}

\begin{figure}[!htbp]
\centering
\includegraphics[width=\textwidth]{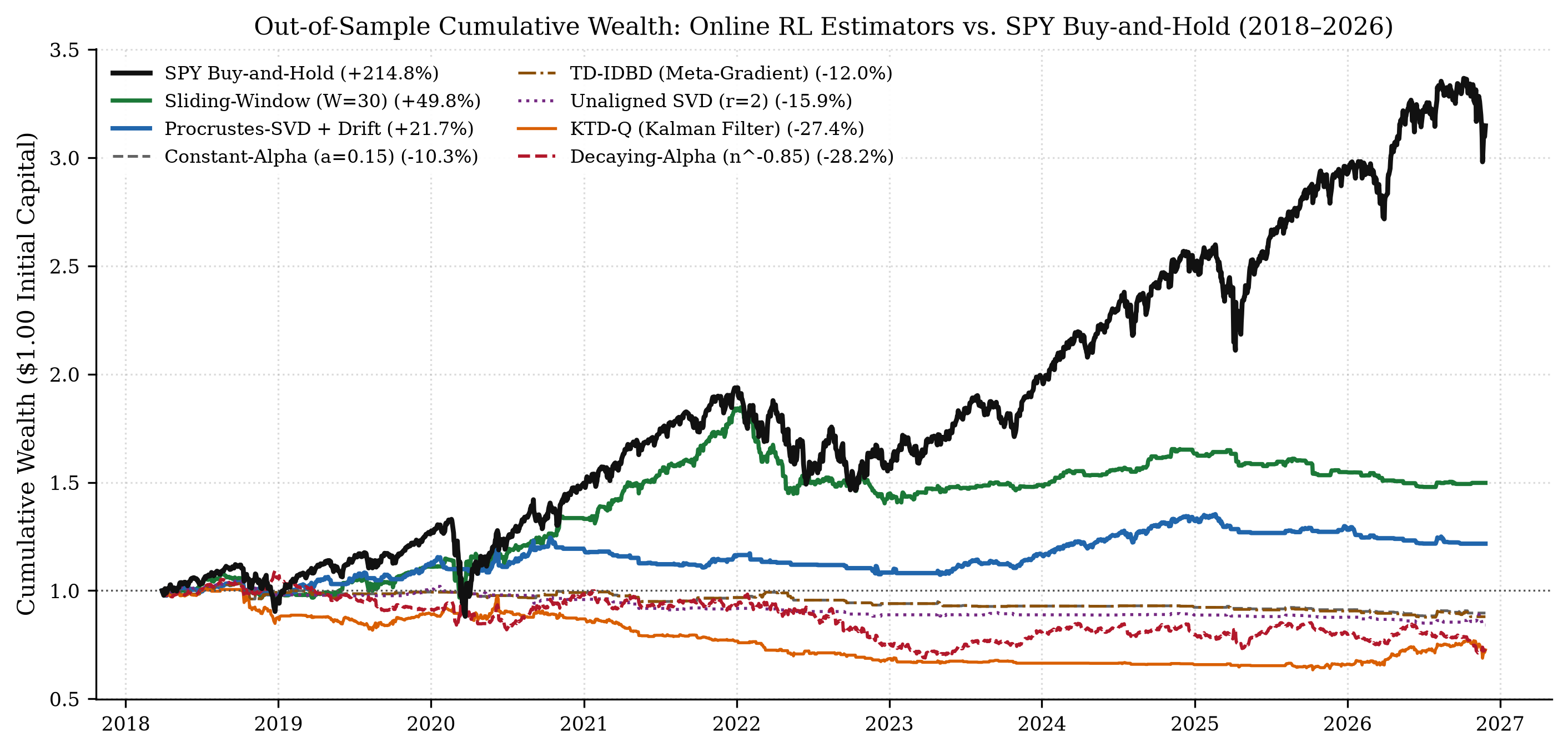}
\caption{Growth of \$1 invested on March 29, 2018 under each strategy, daily SPY data to November 27, 2026, after 2\,bp trading costs. Sliding-Window (+49.8\%) and Procrustes-SVD + Drift (+21.7\%; smallest maximum drawdown, $-13.7\%$) are the only learners that end above \$1. Decaying-Alpha ($-28.2\%$) and KTD-Q ($-27.4\%$) lose the most. Buy-and-hold ends highest (+214.8\%) but also suffers a large drawdown ($-33.7\%$).}\label{fig:spy}
\end{figure}

Table~\ref{tab:spy} reports, for each learner and for the buy-and-hold benchmark: cumulative return, Sharpe ratio, maximum drawdown, the average size of the TD error $|\delta_t|$, the average step size $\bar\alpha_t$, the \emph{flip rate} (the fraction of days on which the position changed), and the share of days spent in each position. Figure~\ref{fig:spy} shows the growth of \$1 for every strategy. Table~\ref{tab:qvals} shows the action values learned by Procrustes-SVD + Drift at the end of the sample.

\begin{table}[!htbp]
\centering
\caption{Online performance on daily SPY data, March 29, 2018 to November 27, 2026 (2,179 trading days; 2\,bp trading cost). Flip rate is the fraction of days on which the position changed. Position mix gives the share of days Flat / Half-Long / Full-Long / Short.}\label{tab:spy}
\small
\resizebox{\textwidth}{!}{%
\begin{tabular}{@{}lccccccc@{}}
\toprule
Learner & Cum.\ return & Sharpe & Max drawdown & Mean $|\delta_t|$ & Mean $\alpha_t$ & Flip rate & Position mix (F / 0.5L / 1L / S) \\
\midrule
KTD-Q (Kalman filter)        & $-27.4\%$ & $-0.44$ & $-37.2\%$ & 0.26 & 0.165 & 28.7\% & 56\% / 11\% / 12\% / 21\% \\
TD-IDBD (meta-gradient)      & $-12.0\%$ & $-0.42$ & $-15.2\%$ & 0.06 & 0.150 & 14.0\% & 90\% / 3\% / 4\% / 3\% \\
Procrustes-SVD + Drift       & $+21.7\%$ & $0.39$  & $-13.7\%$ & 0.21 & 0.180 & 16.1\% & 55\% / 26\% / 16\% / 3\% \\
Sliding-Window ($W=30$)      & $+49.8\%$ & $0.49$  & $-24.0\%$ & 0.07 & 0.055 & 43.8\% & 52\% / 18\% / 19\% / 11\% \\
Unaligned SVD ($r=2$)        & $-15.9\%$ & $-0.50$ & $-20.1\%$ & 0.07 & 0.150 & 13.7\% & 83\% / 12\% / 3\% / 2\% \\
Constant-Alpha ($\alpha=0.15$) & $-10.3\%$ & $-0.36$ & $-14.6\%$ & 0.06 & 0.150 & 13.9\% & 90\% / 3\% / 4\% / 3\% \\
Decaying-Alpha ($n^{-0.85}$) & $-28.2\%$ & $-0.26$ & $-37.0\%$ & 0.51 & 0.043 & 39.6\% & 3\% / 20\% / 37\% / 40\% \\
\midrule
Buy-and-hold (always Full-Long) & $+214.8\%$ & $0.79$ & $-33.7\%$ & --- & --- & 0.0\% & 0\% / 0\% / 100\% / 0\% \\
\bottomrule
\end{tabular}}
\end{table}

\begin{table}[!htbp]
\centering
\caption{Action values learned by Procrustes-SVD + Drift at the end of the sample (November 27, 2026, following a market decline earlier that month). The best action in each state is shown in the last column.}\label{tab:qvals}
\small
\begin{tabular}{@{}lccccc@{}}
\toprule
Market state & Flat (0) & Half-Long (+0.5) & Full-Long (+1) & Short ($-0.5$) & Best action \\
\midrule
State 0 (bear, low volatility)  & $+0.053$ & $-0.026$ & $-0.197$ & $-0.054$ & Flat \\
State 1 (bear, high volatility) & $+0.052$ & $-0.097$ & $+0.022$ & $-0.067$ & Flat \\
State 2 (bull, low volatility)  & $+0.075$ & $+0.022$ & $-0.069$ & $-0.031$ & Flat \\
State 3 (bull, high volatility) & $+0.060$ & $+0.026$ & $-0.010$ & $-0.103$ & Flat \\
\bottomrule
\end{tabular}
\end{table}

\subsection{Findings: when the best action changes, adaptivity wins}

Comparing Table~\ref{tab:spy} with the simulation results in Table~\ref{tab:mc} shows a reversal.

\begin{enumerate}[leftmargin=*]
\item \textbf{The simulation winners lose money.} Decaying-Alpha and Unaligned SVD, the best learners in the simulation, both lose money in the market ($-28.2\%$ with Sharpe $-0.26$, and $-15.9\%$ with Sharpe $-0.50$). Over 2,179 days, Decaying-Alpha's step size shrinks to an average of $0.043$. It ends with the largest TD errors of any learner ($|\delta_t|=0.51$), meaning its value estimates are furthest from what it observes; it suffers a large drawdown ($-37.0\%$); and it is Short on 40\% of days during a period in which the market rose substantially. This is the loss of plasticity described by \citet{dohare2024}: the learner has stopped being able to update. Unaligned SVD instead ends up Flat (uninvested) on 83\% of days. A possible explanation is that, without the residual features, its inputs carry little information about the recent changes in the market, so its value estimates for the different positions remain close together and it rarely commits to a position; we have not verified this explanation directly.

\item \textbf{Only the adaptive learners earn positive returns.} Of the seven learners, only Sliding-Window ($+49.8\%$, Sharpe 0.49) and Procrustes-SVD + Drift ($+21.7\%$, Sharpe 0.39) end with positive cumulative return and positive Sharpe ratio. Procrustes-SVD + Drift has the smallest maximum drawdown of every strategy tested ($-13.7\%$, against $-24.0\%$ for Sliding-Window and $-33.7\%$ for buy-and-hold), and changes position on 16.1\% of days, compared with 43.8\% for Sliding-Window. It therefore offers a different trade-off: less return than Sliding-Window, but smaller losses and much less trading.

\item \textbf{The Kalman filter over-trades.} KTD-Q loses money in the market too ($-27.4\%$, Sharpe $-0.44$, maximum drawdown $-37.2\%$). Its relatively large effective step size ($\bar\alpha_t=0.165$) and its coupling of all estimates through the covariance matrix make it react strongly to single unusual days. It changes position on 28.7\% of days, paying trading costs each time, and is Short on 21\% of days in a market that tripled in value.

\item \textbf{End-of-sample behavior.} After the market decline of November 2026, Procrustes-SVD + Drift prefers to be Flat in all four states and assigns its lowest value to being fully invested in a bear, low-volatility market ($Q_T(0,\text{Full-Long})=-0.197$; Table~\ref{tab:qvals}). The differences between the action values are small, however, so this should be read as a mild preference rather than a strong signal.

\item \textbf{None of the learners beats buying and holding.} Buy-and-hold has both the highest cumulative return ($+214.8\%$) and the highest Sharpe ratio (0.79). The learners in this study are deliberately simple, with a four-state description of the market, and the purpose of the application is to compare how learning methods cope with change, not to propose a trading strategy. The one dimension on which the adaptive learners improve on buy-and-hold is the size of the worst loss.
\end{enumerate}

\subsection{A second asset: Bitcoin}\label{sec:btc}

\begin{figure}[!htbp]
\centering
\includegraphics[width=\textwidth]{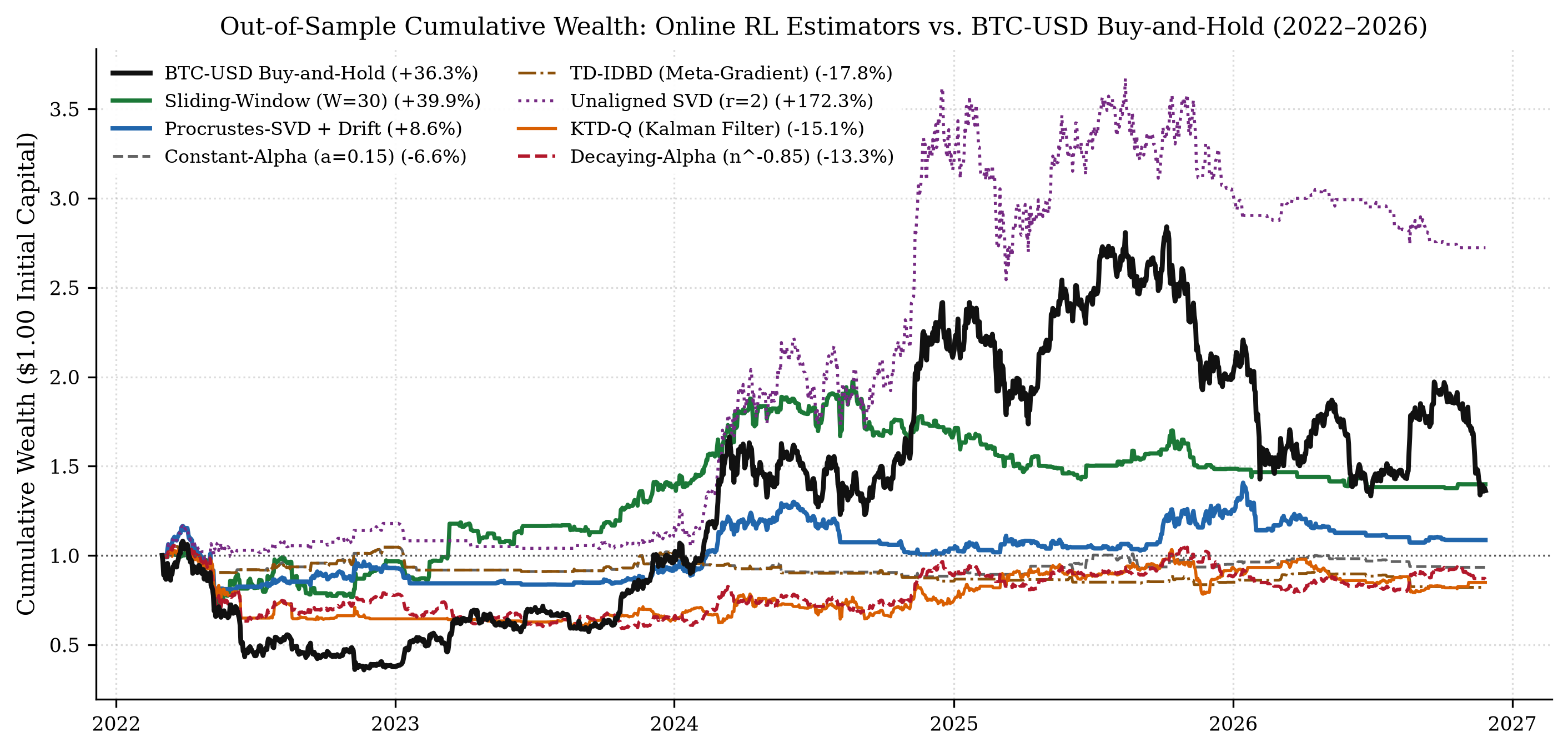}
\caption{Growth of \$1 under each strategy, daily Bitcoin (BTC-USD) data, 2022 to November 27, 2026, after 2\,bp trading costs. Final returns (from the legend): Unaligned SVD $+172.3\%$, Sliding-Window $+39.9\%$, buy-and-hold $+36.3\%$, Procrustes-SVD + Drift $+8.6\%$, Constant-Alpha $-6.6\%$, Decaying-Alpha $-13.3\%$, KTD-Q $-15.1\%$, TD-IDBD $-17.8\%$.}\label{fig:btc}
\end{figure}

As an additional check, we applied the same seven learners to daily prices of Bitcoin quoted in US dollars (BTC-USD) from 2022 to November 27, 2026. Bitcoin is a digital currency; it trades every day of the week and its price fluctuates much more than SPY's. Figure~\ref{fig:btc} shows the results. Over this shorter and more volatile period the ranking differs from SPY: Unaligned SVD has the highest return (about $+172\%$), well above buy-and-hold ($+36.3\%$) and Sliding-Window ($+39.9\%$); Procrustes-SVD + Drift gains $+8.6\%$; and Constant-Alpha ($-6.6\%$), Decaying-Alpha ($-13.3\%$), KTD-Q ($-15.1\%$), and TD-IDBD ($-17.8\%$) lose money. Unaligned SVD's result runs against its poor performance on SPY, and we do not yet have an explanation for it; possible factors include the shorter sample and the different pattern of regimes in this market. The comparison indicates that the ranking of learners on real data depends on the asset and the period, and that results from a single market should be interpreted with care.

\section{Limitations}\label{sec:limits}

Several limitations qualify our conclusions. The simulation uses a deliberately tiny environment whose drift is controlled by a single parameter; this makes exact regret computable, but larger environments with more complex drift may behave differently. In the market application, the four-state description is coarse, the agent's actions do not influence the next state (so the problem is closer to a sequence of related one-step decisions than to a full MDP), and we report results for one cost level and one set of hyperparameters. The claim that the market exhibits policy-inverting drift is inferred from the results rather than tested directly; a direct test would estimate the best position in each state separately for each year. Finally, the Bitcoin results show that the ranking of learners can change across assets and periods.

\section{Conclusion}\label{sec:concl}

The choice of learning method in a changing environment should depend on what kind of change is taking place. When the environment drifts but the best action stays the same, as in our grid for slip probabilities below $3/4$, learners that average over long histories or use low-noise features make the fewest costly mistakes: Decaying-Alpha ($836.7\pm117.2$) and Unaligned SVD ($881.0\pm135.8$) had the lowest regret at high drift, while the Kalman filter and the meta-gradient learner had the highest. When the best action itself appears to change, as in daily US stock-index data, the same long-memory learners lose money ($-28.2\%$ and $-15.9\%$), and only adaptive learners, Sliding-Window ($+49.8\%$) and the proposed Procrustes-SVD + Drift ($+21.7\%$, with the smallest drawdown of all strategies), earn positive returns. For practitioners, the useful first question is therefore not ``is my environment changing?'' but ``does the change reverse which action is best?''

Future work will add trading costs directly to the learning objective (penalizing position changes inside the Kalman update and the Procrustes-SVD learner), extend the state description to several assets at once, and test directly whether, and how often, the best action changes in real data.



\begin{thebibliography}{99}\small

\bibitem[Almgren and Chriss(2001)]{almgren2001} Robert Almgren and Neil Chriss. Optimal execution of portfolio transactions. \emph{The Journal of Risk}, 3(2):5--39, 2001.

\bibitem[Buehler et~al.(2019)]{buehler2019} Hans Buehler, Lukas Gonon, Josef Teichmann, and Ben Wood. Deep hedging. \emph{Quantitative Finance}, 19(8):1271--1291, 2019.

\bibitem[Cheung et~al.(2020)]{cheung2020} Wang Chi Cheung, David Simchi-Levi, and Ruihao Zhu. Reinforcement learning for non-stationary Markov decision processes: The blessing of (more) optimism. In \emph{Proceedings of the 37th International Conference on Machine Learning (ICML)}, volume 119 of \emph{PMLR}, pages 1843--1854, 2020.

\bibitem[Choi and Van~Roy(2006)]{choi2006} David Choi and Benjamin Van Roy. A generalized Kalman filter for fixed point approximation and efficient temporal-difference learning. \emph{Discrete Event Dynamic Systems}, 16(2):207--239, 2006.

\bibitem[Choi et~al.(2000)]{choi2000} Samuel P.~M. Choi, Dit-Yan Yeung, and Nevin L. Zhang. Hidden-mode Markov decision processes for nonstationary sequential decision making. In \emph{Sequence Learning: Paradigms, Algorithms, and Applications}, volume 1828 of \emph{Lecture Notes in Computer Science}, pages 264--287. Springer, 2000.

\bibitem[Dohare et~al.(2024)]{dohare2024} Shibhansh Dohare, J.~Fernando Hernandez-Garcia, Qingfeng Lan, Parash Rahman, A.~Rupam Mahmood, and Richard S. Sutton. Loss of plasticity in deep continual learning. \emph{Nature}, 632(8026):768--774, 2024.

\bibitem[Eckart and Young(1936)]{eckart1936} Carl Eckart and Gale Young. The approximation of one matrix by another of lower rank. \emph{Psychometrika}, 1(3):211--218, 1936.

\bibitem[Feng et~al.(2023)]{feng2023} Fei Feng, Wotao Yin, Alekh Agarwal, and Lin F. Yang. Provably correct optimization and exploration with non-linear policies in non-stationary MDPs. In \emph{Proceedings of the 26th International Conference on Artificial Intelligence and Statistics (AISTATS)}, volume 206 of \emph{PMLR}, pages 10726--10751, 2023.

\bibitem[Fischer(2018)]{fischer2018} Thomas G. Fischer. Reinforcement learning in financial markets -- a survey. FAU Discussion Papers in Economics 12/2018, Friedrich-Alexander-Universit\"at Erlangen-N\"urnberg, Institute for Economics, 2018.

\bibitem[Gajane et~al.(2018)]{gajane2018} Pratik Gajane, Ronald Ortner, and Peter Auer. A sliding-window algorithm for Markov decision processes with arbitrarily changing rewards and transitions. arXiv preprint arXiv:1805.10066, 2018.

\bibitem[Geist and Pietquin(2010)]{geist2010} Matthieu Geist and Olivier Pietquin. Kalman temporal differences. \emph{Journal of Artificial Intelligence Research}, 39:483--532, 2010.

\bibitem[Hambly et~al.(2023)]{hambly2023} Ben Hambly, Renyuan Xu, and Huining Yang. Recent advances in reinforcement learning in finance. \emph{Mathematical Finance}, 33(3):437--503, 2023.

\bibitem[Hamilton(1989)]{hamilton1989} James D. Hamilton. A new approach to the economic analysis of nonstationary time series and the business cycle. \emph{Econometrica}, 57(2):357--384, 1989.

\bibitem[Jaksch et~al.(2010)]{jaksch2010} Thomas Jaksch, Ronald Ortner, and Peter Auer. Near-optimal regret bounds for reinforcement learning. \emph{Journal of Machine Learning Research}, 11(51):1563--1600, 2010.

\bibitem[Kearney et~al.(2019)]{kearney2019} Alex Kearney, Vivek Veeriah, Jaden B. Travnik, Patrick M. Pilarski, and Richard S. Sutton. Learning feature relevance through step size adaptation in temporal-difference learning. arXiv preprint arXiv:1903.03252, 2019.

\bibitem[Moody and Saffell(2001)]{moody2001} John Moody and Matthew Saffell. Learning to trade via direct reinforcement. \emph{IEEE Transactions on Neural Networks}, 12(4):875--889, 2001.

\bibitem[Nevmyvaka et~al.(2006)]{nevmyvaka2006} Yuriy Nevmyvaka, Yi Feng, and Michael Kearns. Reinforcement learning for optimized trade execution. In \emph{Proceedings of the 23rd International Conference on Machine Learning (ICML)}, pages 673--680. ACM, 2006.

\bibitem[Padakandla et~al.(2020)]{padakandla2020} Sindhu Padakandla, K.~J. Prabuchandran, and Shalabh Bhatnagar. Reinforcement learning algorithm for non-stationary environments. \emph{Applied Intelligence}, 50(11):3590--3606, 2020.

\bibitem[Parkinson(1980)]{parkinson1980} Michael Parkinson. The extreme value method for estimating the variance of the rate of return. \emph{The Journal of Business}, 53(1):61--65, 1980.

\bibitem[Sch\"onemann(1966)]{schonemann1966} Peter H. Sch\"onemann. A generalized solution of the orthogonal Procrustes problem. \emph{Psychometrika}, 31(1):1--10, 1966.

\bibitem[Shashua and Mannor(2020)]{shashua2020} Shirli Di-Castro Shashua and Shie Mannor. Kalman meets Bellman: Improving policy evaluation through value tracking. arXiv preprint arXiv:2002.07171, 2020.

\bibitem[Sutton(1992)]{sutton1992} Richard S. Sutton. Adapting bias by gradient descent: An incremental version of delta-bar-delta. In \emph{Proceedings of the 10th National Conference on Artificial Intelligence (AAAI)}, pages 171--176. AAAI Press, 1992.

\bibitem[Touati and Vincent(2020)]{touati2020} Ahmed Touati and Pascal Vincent. Efficient learning in non-stationary linear Markov decision processes. arXiv preprint arXiv:2010.12870, 2020.

\bibitem[Wedin(1972)]{wedin1972} Per-{\AA}ke Wedin. Perturbation bounds in connection with singular value decomposition. \emph{BIT Numerical Mathematics}, 12(1):99--111, 1972.

\bibitem[Wei and Luo(2021)]{wei2021} Chen-Yu Wei and Haipeng Luo. Non-stationary reinforcement learning without prior knowledge: An optimal black-box approach. In \emph{Proceedings of the 34th Conference on Learning Theory (COLT)}, volume 134 of \emph{PMLR}, pages 4300--4354, 2021.

\bibitem[Xu et~al.(2018)]{xu2018} Zhongwen Xu, Hado P. van Hasselt, and David Silver. Meta-gradient reinforcement learning. In \emph{Advances in Neural Information Processing Systems (NeurIPS)}, volume 31, pages 2396--2407, 2018.

\bibitem[Zhou et~al.(2022)]{zhou2022} Huozhi Zhou, Jinglin Chen, Lav R. Varshney, and Ashish Jagmohan. Nonstationary reinforcement learning with linear function approximation. \emph{Transactions on Machine Learning Research}, 2022.

\end{thebibliography}
\end{document}